\pdfoutput=1
\documentclass{article}

\usepackage[preprint,sglblindworkshop]{neurips_2026}
\workshoptitle{AgenticOS}

\usepackage[utf8]{inputenc}
\usepackage[T1]{fontenc}
\usepackage{hyperref}
\hypersetup{
  hidelinks,
  pdftitle={Now or Later: Scheduling Agent Inference Across Real-Time and Batch to Meet SLOs at Lower Cost},
  pdfauthor={Tarun Gopinath, Atul Kulkarni, and Shrikar Katti}
}
\usepackage{url}
\usepackage{booktabs}
\usepackage{amsmath}
\usepackage{amssymb}
\usepackage{graphicx}
\usepackage{xcolor}
\usepackage{tikz}
\usetikzlibrary{positioning, arrows.meta, fit, backgrounds, shapes.geometric}

\title{Now or Later: Scheduling Agent Inference Across Real-Time and Batch\\
to Meet SLOs at Lower Cost}

\author{%
  Tarun Gopinath \\
  Amazon \\
  \texttt{tarungop@amazon.com}
  \And
  Atul Kulkarni \\
  Amazon \\
  \texttt{atukulka@amazon.com}
  \And
  Shrikar Katti \\
  Amazon \\
  \texttt{shrikar@amazon.com}
}

\begin{document}

\maketitle

\begin{abstract}
An agent inference can execute immediately through a real-time streaming API or be deferred to a
batch API that cloud providers price at approximately half the real-time rate. Existing agent
interfaces generally bind a request to one mode before execution. The runtime therefore cannot
revise the mode as conditions change. We identify three requirements for per-inference mode
scheduling: (i)~the agent definition must abstract the inference mode; (ii)~agent execution must be decoupled from the
client-facing API; and (iii)~a scheduler must adapt the mode dynamically to latency and cost
objectives. We present \textsc{Conductor}, a design that satisfies these requirements, and evaluate
its scheduler in simulation using parameterized per-call latency and cost profiles. Given an SLO,
the scheduler selects an operating point on the cost--attainment frontier. With exact step-count
estimates, an SLO-optimized policy meets every simulated deadline at approximately $21\%$ lower
cost than all-immediate execution (cost $0.79$; deadline-feasible oracle cost $0.64$). When a
submitted batch call runs long, the policy launches a duplicate real-time stream at the latest safe
time; both requests are charged. The resulting rescue overhead is tunable, decreasing from
$13.7\%$ at the cost-minimizing p50 setting to $1.1\%$ at p90. A no-rescue variant trades SLO
attainment for lower cost. The task interface supplies an end-to-end SLO, and the runtime selects
the execution mode.
\end{abstract}

\section{Introduction}
\label{sec:intro}

An LLM agent is a workflow that interleaves model inferences, tool calls, and control
flow~\cite{react2023}. Production runtimes commonly provide several ways to execute an inference. We
focus on two modes at opposite ends of the cost--latency trade-off. \textbf{Immediate} inference
uses a synchronous, token-streaming API to minimize time to first token, but incurs the full
real-time price and consumes bounded online capacity. \textbf{Delayed} inference uses a provider
batch API that accumulates requests before submission. It may take minutes or hours and require a
minimum batch size, but cloud providers offer it at approximately a $50\%$ discount relative to
real-time inference~\cite{bedrock-batch,bedrockpricing,openaibatch2024}.

This discount is the primary cost lever studied here. In self-hosted systems, the same scheduling
flexibility can instead improve utilization by moving deferrable work into batches and periods of
low interactive load~\cite{hybridofflineonline} (\S\ref{sec:conclusion}).

In the provider APIs we consider, clients select between these modes through separate
interfaces~\cite{bedrock-batch,openaibatch2024}. The selected mode remains fixed for the request.
This interface asks the client to choose an execution mechanism rather than state the task's
latency requirement. We propose that each agent task carry an explicit end-to-end service-level
objective (SLO). The runtime can then combine this target with its own load, batch-path
state, and observed provider turnaround history to select the execution mode for each inference
call.

We argue that \textbf{execution mode should be a per-inference scheduling decision} made by a
scheduler with system-wide visibility. This model requires three conditions:

\begin{itemize}
  \item \textbf{(i) The agent definition abstracts execution mode without changing workflow
  semantics (\S\ref{sec:spec}).} The scheduler can select immediate or delayed execution at
  runtime while preserving the workflow's prompts, tool behavior, and control flow.
  \item \textbf{(ii) Execution is decoupled from the client API (\S\ref{sec:design}),} allowing the
  runtime to suspend and resume work without holding a client connection open.
  \item \textbf{(iii) The scheduler adapts the mode dynamically (\S\ref{sec:scheduler}),} dividing
  one end-to-end SLO across dependent calls and revising decisions as execution proceeds.
\end{itemize}

We present \textsc{Conductor}, a design that satisfies all three requirements, and evaluate its
scheduler in simulation using parameterized per-call profiles (\S\ref{sec:eval}). The scheduler
requires an explicit SLO supplied by the client or deployment.

\section{Mode-Portable Agentic Execution Model}
\label{sec:spec}

We implement agents using the typed Java dataflow DSL described in prior
work~\cite{middleware2026}. Agent authors chain type-safe combinators. These combinators construct
an immutable, mode-neutral workflow graph, and typed edges carry agent state between operations.
The Java type system checks each operation's input and output contract as the graph is assembled.
Consequently, execution mode is absent from the agent definition. Mode portability requires both
execution paths to preserve the same prompts, tool behavior, control flow, and typed values.
Otherwise, selecting a mode would change the workflow rather than only its execution strategy.

The graph is built from a small set of combinators. \texttt{map} applies stateless transformations
such as prompt construction, response parsing, and tool dispatch; \texttt{iterate} expresses
bounded loops such as ReAct~\cite{react2023}; \texttt{branch} and \texttt{parallelBranch} express conditional and
parallel fan-out; and \texttt{compose} delegates to another registered agent. The key operator is
\texttt{infer}. It is a first-class graph node rather than an opaque model call hidden inside
\texttt{map}. Each \texttt{infer} node declares a prompt, model configuration, and typed result.
This node creates a suspension boundary where the runtime can select an execution strategy without
changing the graph's functional semantics.

\textsc{Conductor} uses this boundary to choose an implementation independently for every
inference call. An immediate decision invokes the streaming interface inline and forwards tokens
as they arrive. A delayed decision checkpoints the graph state, submits the inference through the
batch path, correlates the eventual result with the suspended invocation, and resumes the same
continuation. Thus, the DSL separates \emph{what} the agent computes from \emph{when and how} each
model call executes. Our implementation uses this typed dataflow runtime. The same scheduling
design could apply to frameworks that expose inference boundaries and keep execution mode out of
the agent definition.

\section{Decoupling Execution from the Client}
\label{sec:design}

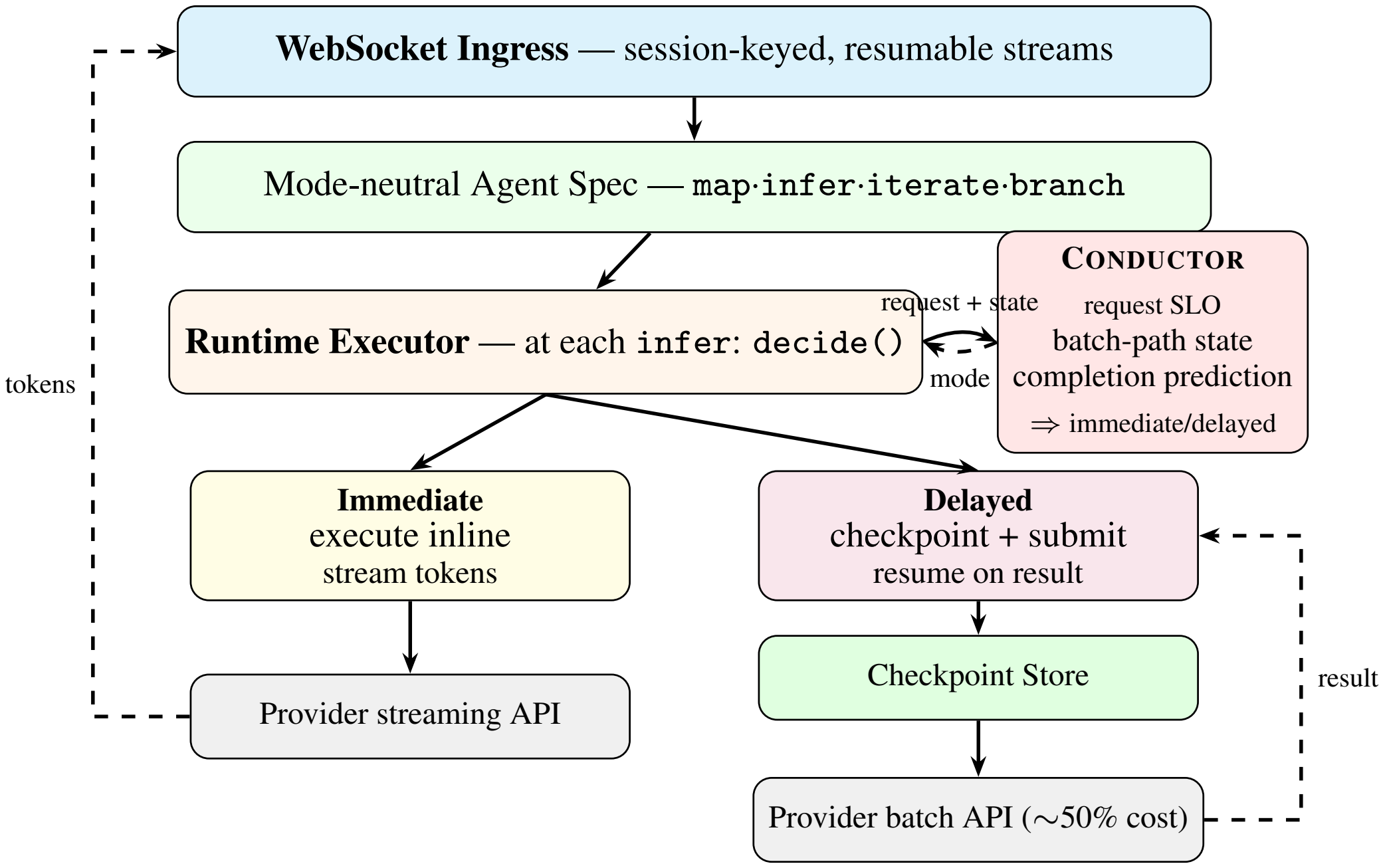
\begin{figure}[t]
\centering
\resizebox{\columnwidth}{!}{%
\begin{tikzpicture}[
  every node/.style={font=\small},
  layer/.style={draw, rounded corners, minimum width=8.0cm, minimum height=0.7cm,
    align=center, font=\footnotesize},
  runtime/.style={draw, rounded corners, minimum width=5.7cm, minimum height=0.8cm,
    align=center, font=\footnotesize},
  path/.style={draw, rounded corners, minimum width=3.4cm, minimum height=1.0cm,
    align=center, font=\scriptsize},
  resource/.style={draw, rounded corners, minimum width=3.4cm, minimum height=0.65cm,
    align=center, font=\scriptsize},
  sched/.style={draw, rounded corners, minimum width=2.4cm, minimum height=1.6cm,
    align=center, font=\scriptsize},
  arr/.style={-{Stealth[length=1.6mm]}, thick},
  ret/.style={-{Stealth[length=1.6mm]}, thick, dashed},
]

\node[layer, fill=cyan!12] (ws) at (0,6.4)
  {\textbf{WebSocket Ingress} --- session-keyed, resumable streams};
\node[layer, fill=green!8] (spec) at (0,5.35)
  {Mode-neutral Agent Spec --- \texttt{map}·\texttt{infer}·\texttt{iterate}·\texttt{branch}};
\node[runtime, fill=orange!8] (binding) at (-1.15,4.15)
  {\textbf{Runtime Executor} --- at each \texttt{infer}: \texttt{decide()}};
\node[sched, fill=red!10] (cond) at (3.55,4.15)
  {\textbf{\textsc{Conductor}}\\[2pt]\tiny request SLO\\batch-path state\\completion prediction\\[2pt]\tiny $\Rightarrow$ immediate/delayed};

\node[path, fill=yellow!12] (imm) at (-2.2,2.65)
  {\textbf{Immediate}\\\footnotesize execute inline\\stream tokens};
\node[path, fill=purple!10] (del) at (2.2,2.65)
  {\textbf{Delayed}\\\footnotesize checkpoint + submit\\resume on result};
\node[resource, fill=gray!12] (stream) at (-2.2,1.25)
  {Provider streaming API};
\node[resource, fill=green!12] (ckpt) at (2.2,1.55)
  {Checkpoint Store};
\node[resource, fill=gray!12] (batch) at (2.2,0.45)
  {Provider batch API ($\sim$50\% cost)};

\draw[arr] (ws) -- (spec);
\draw[arr] (spec) -- (binding);
\draw[arr] (binding.east) to[out=25,in=155]
  node[above, font=\tiny] {request + state} (cond.west);
\draw[ret] (cond.west) to[out=205,in=-25]
  node[below, font=\tiny] {mode} (binding.east);
\draw[arr] (binding.south) -- (imm.north);
\draw[arr] (binding.south) -- (del.north);
\draw[arr] (imm.south) -- (stream.north);
\draw[arr] (del.south) -- (ckpt);
\draw[arr] (ckpt.south) -- (batch.north);
\draw[ret] (stream.west) -- ++(-0.75,0) |- node[pos=0.25, left, font=\tiny] {tokens} (ws.west);
\draw[ret] (batch.east) -- ++(0.75,0) |- node[pos=0.25, right, font=\tiny] {result} (del.east);

\end{tikzpicture}%
}
\caption{Architecture. At each inference step, \textsc{Conductor} selects immediate streaming or
checkpoint-and-batch execution from the request SLO and current system state. The runtime executes
the selected mode.}
\label{fig:arch}
\end{figure}

\textsc{Conductor} is integrated with the runtime (Figure~\ref{fig:arch}). Its decision API accepts
the request SLO and system state and returns \textsc{immediate} or \textsc{delayed}; the runtime
executes the selected mode. Delayed execution requires decoupling both the connection and workflow
progress from the client-facing API.

\paragraph{Connection decoupling.} Clients submit requests under stable session identifiers over
WebSocket~\cite{websocket2011}. Session and result state are independent of the socket, and
sequence-numbered output allows reconnection from the last acknowledged cursor. Deferred work can
therefore complete without holding a connection open or exposing its execution mode.

\paragraph{Per-step decisions.} At each inference boundary, the runtime calls
\texttt{decide(request, stepContext)}. Immediate calls execute inline and stream tokens. Delayed
calls atomically checkpoint workflow state, enter the batch inference path described in prior
work~\cite{middleware2026}, and resume when their results arrive without re-executing prior steps.
We treat that path as opaque except for its commitment state and result callback.

\paragraph{Post-commitment rescue.} A committed batch request cannot be converted back to
immediate execution. Depending on the configured rescue policy, the runtime can start a duplicate
real-time request if the result has not arrived by the latest safe time. The first usable result
resumes the workflow, but the provider charges for both requests. This fallback limits misses
caused by batch-tail latency, but increases cost.

\section{Adapting the Mode Dynamically}
\label{sec:scheduler}

The scheduler operates on an \emph{agent job}: one execution that issues a sequence of dependent
inference calls under a single end-to-end SLO. Call $c_{i+1}$ cannot start until $c_i$ returns, so
batching an intermediate call delays every subsequent call. The scheduler must allocate one
deadline budget across a sequence whose final length is not known in advance. It first divides the
budget across the estimated sequence (\S\ref{sec:budget}) and then assigns each call a mode under
that budget and the selected cost objective (\S\ref{sec:policy}).

\subsection{Budgeting Across the Inference Sequence}
\label{sec:budget}

At job start, the scheduler estimates the number of inference calls, $\hat{k}$, from the
\emph{agent profile}. The profile captures the agent type, configuration, and expected
orchestration shape. A single-shot RAG agent~\cite{rag2020} may issue one inference, whereas a
ReAct loop~\cite{react2023} may issue a variable number based on intermediate tool results and its
stopping condition. A deployment can derive conservative estimates from static bounds (e.g.,
maximum iterations) or execution history; unseen tasks can default to an upper bound or immediate
execution. Given deadline $T$, start time $t_0$, and estimate $\hat{k}$, the scheduler assigns each
call a \emph{per-step sub-deadline}. At step $i$, issued at time $t$ with
$r = \hat{k} - i$ estimated calls remaining (with $i$ starting at zero), the sub-deadline is
\[
  d_i \;=\; t \;+\; \frac{(t_0 + T) - t}{\max(1, r)}.
\]
This equation divides the remaining budget equally among the estimated remaining steps. The
decision is therefore both call-specific and job-aware: a step is batchable only if its budget can
absorb batch latency while preserving sufficient time for subsequent calls.
Equal division is a simple heuristic, not an optimal allocation; the mechanism also supports
nonuniform budgets derived from predicted inference and tool latencies.

The scheduler recomputes these terms after each call. A job that consumes budget faster than
expected or exceeds its estimated sequence length shifts toward immediate execution for its
remaining steps.

\subsection{Scheduling Policy}
\label{sec:policy}

\paragraph{Admission.} A call executes \textsc{immediate} when its sub-deadline cannot accommodate
the predicted batch turnaround. Otherwise, it enters the delayed path. Because the scheduler
recomputes the budget after every step, jobs running behind schedule shift toward immediate
execution; jobs ahead of schedule can defer more calls.

\paragraph{Pre-submission diversion.} Before the delayed path reports a call as committed, the
scheduler rechecks its deadline against a selected turnaround percentile plus a safety margin.
Calls that no longer have enough time are diverted to the real-time API. After commitment, the
selected mode is fixed.

\paragraph{Post-commitment rescue.} After commitment, the scheduler may invoke the rescue
mechanism described in \S\ref{sec:design} at the latest time that can still meet the sub-deadline.
Enabling rescue trades duplicate cost for protection against batch-tail latency; disabling it
permits deadline misses.

Decision quality depends on two predictions. The per-job step count $\hat{k}$ determines how the
job budget is divided (\S\ref{sec:budget}). Underestimating it gives early calls too much time and
can starve later calls; overestimating it reduces potential savings.

The second prediction is provider-controlled batch turnaround, which has high variance.
\textsc{Conductor} maintains an empirical distribution for each model and batch size, schedules
against a selected percentile plus margin, and updates the distribution as calls complete. When
turnaround variance consumes the available budget, only jobs with looser deadlines benefit from
batching. \S\ref{sec:eval} evaluates sensitivity to both predictions.

\section{Evaluation}
\label{sec:eval}

We evaluate three questions: whether per-call mode selection reduces cost while preserving an
end-to-end deadline; how scheduling percentile and rescue change the cost--attainment trade-off;
and how step-count error affects the result. We compare \textsc{Conductor} with policies that bind
execution mode before a job begins, reflecting the interface limitation that motivates this work.
These baselines isolate the benefit of revisable decisions rather than represent every adaptive
scheduler; the oracle quantifies headroom for stronger allocation policies.

\subsection{Experimental Setup}

\paragraph{Workload.} A seeded discrete-event simulator executes streams of agent jobs. Each job
contains dependent inference calls governed by one end-to-end deadline. We normalize tightness as
$R=\text{deadline}/(k \times \text{batch p50 per call})$, where $k$ is the true call count. Small
$R$ permits few delayed calls; larger $R$ permits more. We sample $R$ log-uniformly from $0.1$ to
$30$; approximately one third of jobs fall in the partially batchable range $R\approx0.5$--$3$.
Jobs arrive as a Poisson process at $0.5$ jobs/s and use a Sonnet-class model with $10$K-token
context. A job has $k\in\{1,2,3,5,8\}$ calls (mean approximately $3$), each producing
$200$--$2{,}000$ tokens. The delayed-path model uses batch sizes of $8$--$64$ records and up to
$120$\,s of pre-commitment delay. The headline comparison and percentile sweep use exact step
counts ($\hat{k}=k$), $32$ replicas of $2{,}000$ jobs, and $95\%$ confidence intervals.

\paragraph{Latency and cost model.} An immediate call takes
$\mathrm{TTFT}(\text{context}, \text{tier}) +
n_{\text{out}}/\text{speed}(\text{tier})$. Output speed and time to first token come from published
per-model measurements~\cite{artificialanalysis}: approximately $40$--$90$\,tokens/s and
$0.8$--$2.9$\,s TTFT at $10$K context. A delayed call resamples turnaround measurements collected
from evaluation runs in prior work~\cite{middleware2026}. The empirical distribution is
heavy-tailed, with a median of
approximately $49$\,minutes and p90 of approximately $7$\,hours. We normalize cost to one
immediate call: immediate costs $1.0$, delayed costs $0.5$, and a rescued call costs $1.5$ because
both requests are charged. The controls are the batch-turnaround percentile and whether to rescue
a late batch result. Here p50 and p90 denote the empirical batch-turnaround quantile used as the
completion-time prediction.

\paragraph{Tool calls.} The simulator does not model tool calls as separate events. Instead, the
per-step model treats nominal tool overhead as part of its latency variation. The evaluation thus
applies to inference-dominated workflows, not workloads with substantial, heavy-tailed,
rate-limited, or failure-prone tools.

\paragraph{Scope and assumptions.} This simulation evaluates the scheduling policy rather than a
production guarantee. It assumes admitted real-time requests follow the modeled latency and omits
provider throttling, contention, failures, and rate limits. These effects consume deadline slack
and require deployment-specific calibration; rescue cannot repair immediate-path unavailability.

\paragraph{Policies.} \textsc{All-immediate} and \textsc{all-delayed} establish the latency and
cost extremes. \textsc{Static} fixes half the jobs to each mode using a coarse class label
independent of the deadline. \textsc{Batch-batchable} assigns each job to one mode according to
whether $\hat{k}$ calls fit under the selected batch percentile. \textsc{Deadline-aware} decides
per call and rescues late delayed calls; \textsc{deadline-aware-cost} disables rescue. An oracle
with perfect realized latencies provides the minimum-cost deadline-feasible assignment.

\paragraph{Deadline attainment and cost.} Table~\ref{tab:results} shows the main result. In the
headline sweep, the cost-minimizing
\textsc{deadline-aware} setting meets every simulated deadline at relative cost $0.791$:
approximately $21\%$ below
\textsc{all-immediate}, although still above the $0.642$ deadline-feasible oracle cost. It is the
only non-oracle policy among those evaluated that combines $100\%$ SLO attainment with a cost
below $1.0$.

Assigning one mode to an entire job leaves savings on the table or misses deadlines.
\textsc{Batch-batchable} lowers cost to $0.702$ but attains only $85.1\%$ of deadlines. At the same
p50 setting, no-rescue \textsc{deadline-aware-cost} costs slightly less ($0.695$) but attains only
$79.1\%$. \textsc{Deadline-aware} closes this attainment gap by starting a duplicate real-time
call at the latest safe time when a submitted batch result is overdue.

\begingroup
  \small
  \centering
  \refstepcounter{table}
  \textbf{Table \thetable:} Cost and SLO attainment at p50 and p90 ($95\%$ CI;
  $32{\times}2{,}000$ jobs). Cost is relative to all-immediate.
  Figure~\ref{fig:tradeoffs}(a) shows representative p50 and p90 operating points.
  \label{tab:results}

  \par\vspace{0.25em}
  \renewcommand{\arraystretch}{0.94}
  \begin{tabular}{@{}lcc@{}}
    \toprule
    Policy (setting) & SLO attainment (\%) & Rel.\ cost \\
    \midrule
    \textsc{all-immediate} & $100.0$        & $1.000$ \\
    \textsc{all-delayed}   & $49.3 \pm 0.3$ & $0.500$ \\
    \textsc{static}        & $74.5 \pm 0.4$ & $0.750 \pm 0.002$ \\
    \textsc{batch-batchable} & $85.1 \pm 0.2$ & $0.702 \pm 0.002$ \\
    \textsc{oracle} (feasible bound) & $100.0$ & $0.642 \pm 0.001$ \\
    \midrule
    \multicolumn{3}{@{}l}{\textsc{deadline-aware} \emph{--- SLO-optimized (rescue)}} \\
    \quad at p50 (cost-min) & $100.0$       & $0.791 \pm 0.002$ \\
    \quad at p90            & $100.0$       & $0.860 \pm 0.002$ \\
    \multicolumn{3}{@{}l}{\textsc{deadline-aware-cost} \emph{--- no rescue}} \\
    \quad at p50            & $79.1 \pm 0.3$ & $0.695 \pm 0.002$ \\
    \quad at p90            & $98.0 \pm 0.1$ & $0.850 \pm 0.002$ \\
    \bottomrule
  \end{tabular}
\par
\endgroup

\paragraph{Selecting an operating point.} Figure~\ref{fig:tradeoffs}(a) summarizes the batch-turnaround
percentile. Without rescue, a more conservative percentile raises attainment from $79\%$ to
$98\%$, but raises relative cost from $0.70$ to $0.85$ by executing more calls immediately.

With rescue enabled, attainment remains $100\%$ throughout the sweep. Cost is U-shaped and reaches
its minimum of $0.79$ at p50, with $13.7\%$ rescue overhead. Overhead falls to $1.1\%$ at p90 and
$0.4\%$ at p95 as conservative admission sends more calls immediately. These controls span
lower-cost best-effort to $100\%$ attainment in this workload.

\paragraph{Sensitivity to step-count error.} The headline result assumes $\hat{k}=k$. A separate
sweep uses a fixed $14{,}645$\,s deadline
(approximately five batch medians) and perturbs $\hat{k}$. With a known step count,
\textsc{deadline-aware} attains $100\%$ at relative cost $0.697$. Increasing unbiased lognormal
error from $\sigma=0$ to $0.25$ lowers attainment to $93.7\%$ and raises cost to $0.710$; at
$\sigma=1.0$, attainment falls to $87.5\%$ and cost rises to $0.752$. Thus, at
$\sigma=0.25$, the policy remains $29\%$ cheaper than all-immediate but no longer preserves the
headline $100\%$ attainment.

Direction also matters. At fixed $\sigma=0.25$, a log-space bias of $-0.7$ reduces the mean
estimate from $3.06$ to $1.64$ calls and lowers attainment to $71.1\%$. A bias of $+0.7$ raises the
mean estimate to $6.38$ calls and restores $100\%$ attainment at relative cost $0.787$, retaining
approximately $21\%$ savings over all-immediate. Underestimation gives early calls too much budget
and can starve calls omitted from the estimate. Rescue cannot repair this end-to-end budget error.
Conservative overestimation preserves more deadline margin by sending more calls to the immediate
path. The headline cost-and-attainment claim therefore depends on exact or sufficiently
conservative step-count estimates: overestimation sacrifices savings, whereas underestimation can
exhaust slack before unanticipated calls execute. Figure~\ref{fig:tradeoffs}(b) shows this trade-off.

\begin{figure}[t]
\centering
\begin{minipage}[t]{0.49\linewidth}
  \centering
  \begin{tikzpicture}[x=0.094cm,y=6.4cm,font=\scriptsize]
    \draw[->] (48,0.60) -- (104,0.60);
    \draw[->] (48,0.60) -- (48,1.03);
    \node at (76,0.555) {SLO attainment (\%)};
    \node[rotate=90] at (44.5,0.815) {Relative cost};
    \foreach \x in {50,75,100} {
      \draw[gray!30] (\x,0.60) -- (\x,1.02);
      \node[below] at (\x,0.60) {\x};
    }
    \foreach \y/\lab in {0.65/.65,0.80/.80,0.95/.95} {
      \draw[gray!30] (48,\y) -- (103,\y);
      \node[left] at (48,\y) {\lab};
    }
    \draw[green!50!black,dashed,thick] (48,0.642) -- (103,0.642);
    \node[green!40!black,above] at (91,0.642) {oracle};
    \draw[orange!85!black,thick] (79.1,0.695) -- (98.0,0.850);
    \draw[orange!85!black] (78.8,0.695) -- (79.4,0.695);
    \draw[orange!85!black] (79.1,0.693) -- (79.1,0.697);
    \draw[orange!85!black] (97.9,0.850) -- (98.1,0.850);
    \draw[orange!85!black] (98.0,0.848) -- (98.0,0.852);
    \fill[orange!85!black] (79.1,0.695) circle (1.1pt);
    \fill[orange!85!black] (98.0,0.850) circle (1.1pt);
    \node[orange!85!black,below right] at (79.1,0.695) {p50};
    \node[orange!85!black,above left=1pt] at (98.0,0.850) {p90};
    \draw[blue!70!black,thick] (100,0.86) -- (100,0.791);
    \node[blue!70!black,left=2pt] at (100,0.791) {p50};
    \node[blue!70!black,left=2pt] at (100,0.86) {p90};
    \fill[blue!70!black] (100,0.791) circle (1.25pt);
    \fill[blue!70!black] (100,0.86) circle (1.25pt);
    \fill[gray!80] (100,1.0) rectangle +(1.2,0.008);
    \node[gray!80,left] at (100,1.0) {immediate};
    \node[orange!85!black] at (66,0.91) {No rescue};
    \node[blue!70!black] at (87,0.98) {Rescue};
  \end{tikzpicture}\\[-0.4em]
  \small (a) Scheduling percentile and rescue policy.
\end{minipage}\hfill
\begin{minipage}[t]{0.49\linewidth}
  \centering
  \begin{tikzpicture}[x=0.29cm,y=14.5cm,font=\scriptsize]
    \draw[->] (84,0.60) -- (102,0.60);
    \draw[->] (84,0.60) -- (84,0.79);
    \node at (93,0.578) {SLO attainment (\%)};
    \node[rotate=90] at (82.7,0.695) {Relative cost};
    \foreach \x in {85,90,95,100} {
      \draw[gray!30] (\x,0.60) -- (\x,0.785);
      \node[below] at (\x,0.60) {\x};
    }
    \foreach \y/\lab in {0.65/.65,0.70/.70,0.75/.75} {
      \draw[gray!30] (84,\y) -- (101.5,\y);
      \node[left] at (84,\y) {\lab};
    }
    \draw[green!50!black,dashed,thick] (84,0.642) -- (101.5,0.642);
    \node[green!40!black,above] at (88,0.642) {oracle};
    \draw[blue!70!black,thick]
      (100,0.697) -- (93.7,0.710) -- (87.5,0.752);
    \fill[blue!70!black] (100,0.697) circle (1.1pt);
    \fill[blue!70!black] (93.7,0.710) circle (1.1pt);
    \fill[blue!70!black] (87.5,0.752) circle (1.1pt);
    \node[blue!70!black,above left=1pt] at (100,0.697) {$\sigma=0$};
    \node[blue!70!black,above right=1pt] at (93.7,0.710) {$\sigma=.25$};
    \node[blue!70!black,above left=1pt] at (87.5,0.752) {$\sigma=1$};
  \end{tikzpicture}\\[-0.4em]
  \small (b) Step-count estimation error.
\end{minipage}
\caption{Selected cost--attainment operating points. (a) Rescue protects attainment; no rescue
favors cost. (b) Step-count error lowers attainment and raises cost.}
\label{fig:tradeoffs}
\end{figure}

\section{Related Work}
\label{sec:related}

\paragraph{Agent and SLO-aware scheduling.} Autellix schedules and preempts calls within agent
programs~\cite{autellix}, Parrot exposes cross-request dataflow~\cite{parrot}, and Teola optimizes
workflow graphs~\cite{teola}. DistServe~\cite{distserve} and JITServe~\cite{jitserve} target
request-level SLOs using online-serving mechanisms such as continuous batching~\cite{orca},
PagedAttention~\cite{vllm}, and chunked prefill~\cite{sarathi}. These systems optimize call order or
online execution; \textsc{Conductor} instead selects between immediate and delayed modes for each
call under a job deadline.

\paragraph{Cost-aware and hybrid inference.} Routing and cascading reduce cost through model
selection~\cite{frugalgpt,routellm}, whereas \textsc{Conductor} preserves the model and changes its
execution mode. Hybrid offline--online schedulers mix independent batch and interactive requests at
the cluster level~\cite{hybridofflineonline}. These approaches are complementary to per-call mode
selection within an agent job.

\section{Conclusion}
\label{sec:conclusion}

\textsc{Conductor} makes execution mode a per-call decision under an agent job's deadline. With
exact step counts, it meets every simulated deadline at $21\%$ below all-immediate cost. Moderate
unbiased error ($\sigma=0.25$) retains a $29\%$ reduction but lowers attainment to $93.7\%$;
conservative overestimation restores $100\%$ at approximately $21\%$ savings. The headline result
therefore requires exact or conservative estimates. Provider-hosted systems can capture batch
discounts; self-hosted systems could instead improve utilization~\cite{orca,hybridofflineonline}.
Future work includes production validation with tool and provider-capacity effects.

\bibliographystyle{plain}
\bibliography{references}

@article{middleware2026,
  title   = {Substrate-Portable Execution for Production {LLM} Workflows},
  author  = {Gopinath, Tarun and Kulkarni, Atul and Rajakumar, Vijay and Katti, Shrikar and Govindarajen, Parthasarathy},
  journal = {arXiv preprint arXiv:2609.06128},
  year    = {2026}
}

@inproceedings{orca,
  title     = {{Orca}: A Distributed Serving System for Transformer-Based Generative Models},
  author    = {Yu, Gyeong-In and Jeong, Joo Seong and Kim, Geon-Woo and Kim, Soojeong and Chun, Byung-Gon},
  booktitle = {16th USENIX Symposium on Operating Systems Design and Implementation (OSDI 22)},
  pages     = {521--538},
  year      = {2022}
}

@inproceedings{vllm,
  title     = {Efficient Memory Management for Large Language Model Serving with {PagedAttention}},
  author    = {Kwon, Woosuk and Li, Zhuohan and Zhuang, Siyuan and Sheng, Ying and Zheng, Lianmin and Yu, Cody Hao and Gonzalez, Joseph E. and Zhang, Hao and Stoica, Ion},
  booktitle = {Proceedings of the 29th Symposium on Operating Systems Principles (SOSP 23)},
  year      = {2023}
}

@article{sarathi,
  title   = {{SARATHI}: Efficient {LLM} Inference by Piggybacking Decodes with Chunked Prefills},
  author  = {Agrawal, Amey and Panwar, Ashish and Mohan, Jayashree and Kwatra, Nipun and Gulavani, Bhargav S. and Ramjee, Ramachandran},
  journal = {arXiv preprint arXiv:2308.16369},
  year    = {2023}
}

@inproceedings{react2023,
  title     = {{ReAct}: Synergizing Reasoning and Acting in Language Models},
  author    = {Yao, Shunyu and Zhao, Jeffrey and Yu, Dian and Du, Nan and Shafran, Izhak and Narasimhan, Karthik and Cao, Yuan},
  booktitle = {International Conference on Learning Representations (ICLR)},
  year      = {2023}
}

@inproceedings{rag2020,
  title     = {Retrieval-Augmented Generation for Knowledge-Intensive {NLP} Tasks},
  author    = {Lewis, Patrick and Perez, Ethan and Piktus, Aleksandra and Petroni, Fabio and Karpukhin, Vladimir and Goyal, Naman and K{\"u}ttler, Heinrich and Lewis, Mike and Yih, Wen-tau and Rockt{\"a}schel, Tim and Riedel, Sebastian and Kiela, Douwe},
  booktitle = {Advances in Neural Information Processing Systems},
  volume    = {33},
  pages     = {9459--9474},
  year      = {2020}
}

@techreport{websocket2011,
  title       = {The {WebSocket} Protocol},
  author      = {Fette, Ian and Melnikov, Alexey},
  institution = {Internet Engineering Task Force},
  type        = {RFC},
  number      = {6455},
  year        = {2011},
  doi         = {10.17487/RFC6455}
}

@misc{bedrock-batch,
  title        = {Amazon {Bedrock} Batch Inference},
  author       = {{Amazon Web Services}},
  year         = {2024},
  howpublished = {\url{https://docs.aws.amazon.com/bedrock/latest/userguide/batch-inference.html}}
}

@misc{bedrockpricing,
  title        = {Amazon {Bedrock} Pricing},
  author       = {{Amazon Web Services}},
  year         = {2026},
  howpublished = {\url{https://aws.amazon.com/bedrock/pricing/}},
  note         = {Accessed August 2026}
}

@misc{openaibatch2024,
  title        = {{OpenAI} Batch {API}},
  author       = {{OpenAI}},
  year         = {2024},
  howpublished = {\url{https://platform.openai.com/docs/guides/batch}}
}

@article{autellix,
  title   = {{Autellix}: An Efficient Serving Engine for {LLM} Agents as General Programs},
  author  = {Luo, Michael and Shi, Xiaoxiang and Cai, Colin and Zhang, Tianjun and Wu, Justin and Lin, Xiaocheng and Zaharia, Matei and Gonzalez, Joseph E. and Stoica, Ion},
  journal = {arXiv preprint arXiv:2502.13965},
  year    = {2025}
}

@inproceedings{parrot,
  title     = {{Parrot}: Efficient Serving of {LLM}-based Applications with Semantic Variable},
  author    = {Lin, Chaofan and Han, Zhenhua and Zhang, Chengruidong and Yang, Yuqing and Yang, Fan and Chen, Chen and Qiu, Lili},
  booktitle = {18th USENIX Symposium on Operating Systems Design and Implementation (OSDI 24)},
  year      = {2024}
}

@inproceedings{teola,
  title     = {{Teola}: Towards End-to-End Optimization of {LLM}-based Applications},
  author    = {Tan, Xin and Jiang, Yimin and Yang, Yitao and Xu, Hong},
  booktitle = {Proceedings of the 30th ACM International Conference on Architectural Support for Programming Languages and Operating Systems (ASPLOS 25)},
  year      = {2025}
}

@inproceedings{distserve,
  title     = {{DistServe}: Disaggregating Prefill and Decoding for Goodput-optimized Large Language Model Serving},
  author    = {Zhong, Yinmin and Liu, Shengyu and Chen, Junda and Hu, Jianbo and Zhu, Yibo and Liu, Xuanzhe and Jin, Xin and Zhang, Hao},
  booktitle = {18th USENIX Symposium on Operating Systems Design and Implementation (OSDI 24)},
  year      = {2024}
}

@article{jitserve,
  title   = {{JITServe}: {SLO}-aware {LLM} Serving with Imprecise Request Information},
  author  = {Zhang, Wei and Wu, Zhiyu and Mu, Yi and others},
  journal = {arXiv preprint arXiv:2504.20068},
  year    = {2025}
}

@article{hybridofflineonline,
  title   = {A Hybrid Offline-online Scheduling Method for Large Language Model Inference Optimization},
  author  = {Pang, Bowen and Li, Kai and She, Ruifeng and Wang, Feifan},
  journal = {arXiv preprint arXiv:2502.15763},
  year    = {2025}
}

@article{frugalgpt,
  title   = {{FrugalGPT}: How to Use Large Language Models While Reducing Cost and Improving Performance},
  author  = {Chen, Lingjiao and Zaharia, Matei and Zou, James},
  journal = {arXiv preprint arXiv:2305.05176},
  year    = {2023}
}

@article{routellm,
  title   = {{RouteLLM}: Learning to Route {LLMs} with Preference Data},
  author  = {Ong, Isaac and Almahairi, Amjad and Wu, Vincent and Chiang, Wei-Lin and Wu, Tianhao and Gonzalez, Joseph E. and Kadous, M. Waleed and Stoica, Ion},
  journal = {arXiv preprint arXiv:2406.18665},
  year    = {2024}
}

@misc{artificialanalysis,
  title        = {Artificial Analysis: LLM Performance Leaderboard (output speed and time-to-first-token)},
  author       = {{Artificial Analysis}},
  year         = {2025},
  howpublished = {\url{https://artificialanalysis.ai}},
  note         = {Per-model output tokens/s and TTFT measurements}
}

\end{document}